\documentclass[aps,prl,reprint,superscriptaddress,longbibliography]{revtex4-2}

\usepackage{amsmath,amssymb,amsthm}
\usepackage{dsfont}
\usepackage{xcolor}
\usepackage[colorlinks=true,linkcolor=blue,citecolor=blue,urlcolor=blue]{hyperref}

\newtheorem{theorem}{Theorem}
\newtheorem{proposition}{Proposition}
\newtheorem{lemma}{Lemma}
\theoremstyle{definition}
\newtheorem{definition}{Definition}

\newcommand{\R}{\mathbb{R}}
\newcommand{\C}{\mathbb{C}}
\newcommand{\N}{\mathbb{N}}
\newcommand{\Z}{\mathbb{Z}}
\newcommand{\Q}{\mathbb{Q}}
\newcommand{\id}{\mathds{1}}
\newcommand{\Prob}{\mathbb{P}}
\newcommand{\E}{\mathbb{E}}
\newcommand{\ind}{\mathbf{1}}

\DeclareMathOperator{\re}{Re}
\DeclareMathOperator{\im}{Im}
\newcommand{\ket}[1]{|#1\rangle}
\newcommand{\bra}[1]{\langle#1|}
\newcommand{\braket}[2]{\langle#1|#2\rangle}

\definecolor{darkgreen}{rgb}{0,0.42,0.12}

\begin{document}

\title{Informational completeness for pure quantum states: minimality and stability}

\author{Lukas Liehr}
\email{Contact author: lukas.liehr@biu.ac.il}
\affiliation{Department of Mathematics, Bar-Ilan University, Ramat-Gan 5290002, Israel}

\author{Daniel Omer}
\affiliation{Einstein Institute of Mathematics, The Hebrew University of Jerusalem, Jerusalem 91904, Israel}

\author{Ben Pineau}
\affiliation{Courant Institute School of Mathematics, Computing, and Data Science, New York University, New York, New York 10012, USA}

\author{Mitchell A. Taylor}
\affiliation{Mathematical Institute, University of Oxford, Andrew Wiles Building, Radcliffe Observatory Quarter, Woodstock Road, Oxford OX2 6GG, United Kingdom}

\date{\today}

\begin{abstract}
The classical \emph{Pauli problem} asked whether the position and momentum distributions of a quantum particle determine its wave function, i.e., whether $|\psi|^2$ and $|\mathcal{F}\psi|^2$ determine every pure state $\psi$. Although Bargmann negatively answered this question in the 1940s, here we show that the combination of position and a single additional observable suffices to determine every pure state. More precisely, we construct a unitary operator $U$ on $L^2(\mathbb{R})$ such that the distributions $|\psi|^2$ and $|U\psi|^2$ uniquely determine $\psi$ up to a global phase. This implies a longstanding open conjecture of Wright. We further show that no pair of measurements can determine the state stably, whereas three suitable measurements do, with an error bound uniform over all pure states. Both results are Lean verified and hold on every non-atomic configuration space, but fail in the presence of atoms.
\end{abstract}

\maketitle

\section{Introduction and results}

The state of a quantum particle on the line is described by a wave function $\psi \in L^2(\R)$. The wave function cannot be observed directly, and repeating a measurement on identically prepared particles yields only the probability distribution of the outcomes. A position measurement yields the probability density $|\psi|^2$ and a momentum measurement yields the probability density $|\hat\psi|^2$, where $\hat\psi$ denotes the Fourier transform of $\psi$. The classical \emph{Pauli problem} is to decide whether these two distributions determine $\psi$ up to a global phase \cite{Pauli1933}. It is well known that the answer is negative, i.e., there exist distinct pure states with identical position and momentum distributions \cite{Reichenbach1944,CorbettHurst1977,Vogt1978,Weigert1996}. For example, the Gaussian wave packets $e^{-(1+i)x^2/2}$ and $e^{-(1-i)x^2/2}$ represent distinct states, but both their position and momentum distributions are identical.

The Pauli problem naturally extends beyond position and momentum, and it is the prototype of quantum state tomography under prior information \cite{HeinosaariMazzarellaWolf2013,GrossEtAl2010}, where one asks which and how many measurement settings suffice to identify a pure state.

Throughout this Letter, a measurement setting is described by a unitary operator $U$ on $L^2(\R)$. If $Q$ denotes the position operator, then the outcomes of a measurement of the observable $A_U = U^\dagger Q U$ on the state $\psi$ have the probability density $|U\psi|^2$. Thus, the identity $\id$ corresponds to position and the Fourier transform corresponds to momentum. Moreover, the fractional Fourier transforms correspond to the observables $Q_\vartheta = Q\cos\vartheta+P\sin\vartheta$ with $\vartheta \in [0,2\pi)$, where $P$ denotes the momentum operator. These observables are called \emph{quadratures}, and their outcome distributions are routinely measured in quantum optics \cite{VogelRisken1989,SmitheyEtAl1993,LvovskyRaymer2009}.

More generally, we regard a measure space $(X,\mu)$ as the configuration space of a system with wave functions in $L^2(X,\mu)$, and we describe a measurement setting by a unitary operator on $L^2(X,\mu)$. The particle on the line corresponds to $X = \R$ with the Lebesgue measure. The measurement settings that identify every pure state are the subject of the following definition (see, e.g., \cite{HeinosaariMazzarellaWolf2013,Prugovecki1977,Busch1991,CarmeliEtAl2015Fractional}).

\begin{definition}\label{def:psic}
Let $(X,\mu)$ be a measure space. Unitary operators $U_1,\dots,U_m$ on $L^2(X,\mu)$ are called \emph{informationally complete with respect to pure states} if for all $\psi,\varphi \in L^2(X,\mu)$ with
$$
|U_j\psi| = |U_j\varphi|, \quad j \in \{1,\dots,m\},
$$
there exists $\theta \in \R$ such that $\varphi = e^{i\theta}\psi$.
\end{definition}

In the mathematical literature, operators with this property are said to do phase retrieval \cite{BalanCasazzaEdidin2006}.

In a Hilbert space of finite dimension $n$, a measurement setting is an orthonormal basis, since for a unitary matrix $U$ the entries of $|U\psi|$ are the moduli of the coefficients of $\psi$ with respect to the columns of $U^\dagger$. Mondragon and Voroninski \cite{MondragonVoroninski2013} proved that four generic orthonormal bases are informationally complete with respect to pure states. For $n = 3$ and $n \geq 5$, the optimality of four bases was established by Carmeli, Heinosaari, Schultz, and Toigo \cite{CarmeliEtAl2015Bases}, and the remaining case $n = 4$ was recently settled by Huang and Kim \cite{HuangKim2026}. Moreover, Carmeli, Heinosaari, Kech, Schultz, and Toigo \cite{CarmeliEtAl2016FiveBases} constructed five explicit orthonormal bases from which every pure state can be reconstructed by convex programming in a way that is robust to noise (see also Ref.~\cite{GoyenecheEtAl2015}). If the measurement outcomes are not required to be grouped into bases, i.e., for rank-one positive operator-valued measures, then $4n-4$ generic outcomes suffice by a result of Conca, Edidin, Hering, and Vinzant \cite{ConcaEdidinHeringVinzant2015} (see also Ref.~\cite{BodmannHammen2015}), whereas Heinosaari, Mazzarella, and Wolf \cite{HeinosaariMazzarellaWolf2013} showed that at least $4n-O(\log n)$ outcomes are necessary. The minimal number of outcomes is not known in general \cite{Finkelstein2004,FlammiaSilberfarbCaves2005,BandeiraCahillMixonNelson2014,Vinzant2015,HuangKim2026}.

For the particle on the line, much less is known. The outcome distributions of all quadratures $Q_\vartheta$ with $\vartheta \in [0,2\pi)$ determine every state, pure or mixed \cite{VogelRisken1989,Jaming2014,pineau2026phase}. Kiukas, Lahti, and Pellonp\"a\"a \cite{KiukasLahtiPellonpaa2008} showed that it suffices to consider the quadratures $Q_\vartheta$ for which $\vartheta$ belongs to a countable dense subset of $[0,2\pi)$. The picture changes if one allows only finitely many quadratures: an important recent result of Fang and Hou \cite{FangHou2026} shows that no finite set of quadratures is informationally complete with respect to pure states (see also Refs.~\cite{CarmeliEtAl2015Fractional,AndreysJaming2016} for previous work on this question).

If the unitary operators are replaced by self-adjoint operators, then three operators suffice. Indeed, Jaming and Rathmair \cite{JamingRathmair2023} constructed three bounded self-adjoint operators $T_1,T_2,T_3$ such that $|T_1\psi|,|T_2\psi|,|T_3\psi|$ determine $\psi$ up to a global phase (see \cite[Theorem 1.5]{Liehr2024} for an alternative construction). However, since these operators are not unitary, $|T_j\psi|^2$ is not the probability density of an observable.

The search for finitely many observables that are informationally complete with respect to pure states is motivated by a conjecture of Wright, which is recorded in Ref.~\cite{Vogt1978}. Wright conjectured that there exists an observable which, together with position and momentum, determines every pure state. To the best of our knowledge, this conjecture has remained open, and it was not even known whether any finite number of observables is informationally complete with respect to pure states for the particle on the line.

In the present Letter, we settle the conjecture of Wright, and we study the stability of the reconstruction. Our results are stated for a general configuration space $(X,\mu)$. Besides the separability of $L^2(X,\mu)$, the only assumption is that $(X,\mu)$ is \emph{non-atomic}, i.e., every measurable set of positive measure is the union of two disjoint measurable sets of positive measure. For example, the Lebesgue measure on $\R^k$ is non-atomic, whereas the counting measure on a lattice or on a finite set is not.

\subsection{Uniqueness from two measurements}

The first main result of this Letter resolves the conjecture of Wright in a significantly stronger form than originally stated.

\begin{theorem}\label{thm:two}
Let $(X,\mu)$ be a non-atomic measure space such that $L^2(X,\mu)$ is separable. Then for every $\varepsilon > 0$ there exists a unitary operator $U$ on $L^2(X,\mu)$ with $\|U-\id\| < \varepsilon$ such that $\id$ and $U$ are informationally complete with respect to pure states.
\end{theorem}

For $X = \R$, Theorem \ref{thm:two} shows that position and the single further observable $A_U$ determine every pure state. This gives an affirmative answer to the conjecture of Wright. In particular, momentum is not needed. We prove Theorem \ref{thm:two} by means of an explicit formula that reconstructs every pure state $\psi$, up to a global phase, from the outcome distributions $|\psi|^2$ and $|U\psi|^2$ (see Proposition \ref{prop:reconstruction}).

The next two observations show that Theorem \ref{thm:two} is sharp. First, a single unitary operator $U$ on $L^2(X,\mu)$ is never informationally complete with respect to pure states. Indeed, if $a,b \in L^2(X,\mu)$ are nonzero and have disjoint supports, then the states $\psi = U^\dagger(a+b)$ and $\varphi = U^\dagger(a-b)$ satisfy $|U\psi| = |U\varphi|$, but there exists no $\theta \in \R$ such that $\varphi = e^{i\theta}\psi$. Second, the assumption on $(X,\mu)$ being non-atomic cannot be omitted, since uniqueness from two measurement settings fails as soon as an atom is present (see Proposition \ref{prop:atom}). For $\C^n$, this was known \cite{CarmeliEtAl2015Bases,HuangKim2026}.

\subsection{Stability from three measurements}

In an experiment, the outcome distributions are known only up to statistical errors, and hence a reconstruction of $\psi$ is meaningful only if it is stable with respect to such errors. For a measure space $(X,\mu)$ and $\psi,\varphi \in L^2(X,\mu)$, we denote by
$$
d(\psi,\varphi) = \min_{\theta \in \R} \|\psi-e^{i\theta}\varphi\|.
$$
This is the distance between $\psi$ and $\varphi$ modulo global phase. The following definition captures the stability of the reconstruction.

\begin{definition}\label{def:stable}
Let $(X,\mu)$ be a measure space. Unitary operators $U_1,\dots,U_m$ on $L^2(X,\mu)$ are said to \emph{determine pure states stably} if there exists a constant $C > 0$ such that all $\psi,\varphi \in L^2(X,\mu)$ satisfy
\begin{equation}\label{eq:stable}
d(\psi,\varphi) \leq C \max_{1 \leq j \leq m} \bigl\| \, |U_j\psi|-|U_j\varphi| \, \bigr\|.
\end{equation}
\end{definition}

Since every unitary operator $U$ satisfies $\| \, |U\psi|-|U\varphi| \, \| \leq d(\psi,\varphi)$, the estimate \eqref{eq:stable} holds if and only if the map $\psi \mapsto (|U_1\psi|,\dots,|U_m\psi|)$ is bi-Lipschitz with respect to $d$. Bi-Lipschitz maps in the context of nonlinear reconstruction are studied in \cite{CahillIversonMixon2024,CahillIversonMixonPacker2025}, and the property in Definition \ref{def:stable} is part of a larger program on stable phase retrieval \cite{BandeiraCahillMixonNelson2014,FreemanOikhbergPineauTaylor2024}.

For normalized $\psi$ and $\varphi$, the estimate \eqref{eq:stable} compares two standard distances. Let $T = \tfrac12 \| \ket\psi\bra\psi-\ket\varphi\bra\varphi \|_1$ be the trace distance of the two states and denote by $H_j$ the Hellinger distance of the probability densities $p_j = |U_j\psi|^2$ and $q_j = |U_j\varphi|^2$, which is given by $H_j^2 = \tfrac12 \int_X (\sqrt{p_j}-\sqrt{q_j})^2 \, d\mu$. Then we have $T \leq d(\psi,\varphi) \leq \sqrt2 \, T$ and $\sqrt2 \, H_j = \| \, |U_j\psi|-|U_j\varphi| \, \| \leq d(\psi,\varphi)$, so that \eqref{eq:stable} implies
$$
\max_{1 \leq j \leq m} H_j \leq T \leq \sqrt2 \, C \max_{1 \leq j \leq m} H_j.
$$
Thus, two pure states are close in trace distance if and only if their outcome distributions are close in Hellinger distance, with constants that do not depend on the states. The second main result of this Letter is the content of the following statement.

\begin{theorem}\label{thm:three}
Let $(X,\mu)$ be a non-atomic measure space such that $L^2(X,\mu)$ is separable. Then there exist unitary operators $U_1,U_2,U_3$ on $L^2(X,\mu)$ with $U_1 = \id$ that determine pure states stably.
\end{theorem}

Theorem \ref{thm:three} has to be compared with a result of Cahill, Casazza, and Daubechies \cite{CahillCasazzaDaubechies2016}, who proved that no frame for an infinite-dimensional Hilbert space allows for stable phase retrieval; Alaifari and Grohs \cite{AlaifariGrohs2017} extended this result to continuous frames (see also Ref.~\cite{NeedellPlanSzczepanskiYilmaz2026}). Nevertheless, stable phase retrieval holds on certain infinite-dimensional subspaces of $L^2(\R)$ \cite{CalderbankEtAl2022,ChristPineauTaylor2024,FreemanOikhbergPineauTaylor2024}. Theorem \ref{thm:three} shows that stability on the entire space can be achieved with three unitary operators. This does not contradict Refs.~\cite{CahillCasazzaDaubechies2016,AlaifariGrohs2017}, since for a non-atomic measure space the point evaluations $\psi \mapsto (U_j\psi)(x)$ are not bounded linear functionals on $L^2(X,\mu)$, in the same way as the position eigenstates of a particle on the line are not normalizable.

On the other hand, the result of Cahill, Casazza, and Daubechies shows that in Theorem \ref{thm:three} the assumption on $(X,\mu)$ being non-atomic cannot be omitted. Indeed, let $U_1,\dots,U_m$ be unitary operators on $\ell^2(\Z)$, which is the state space of a particle on a lattice, and let $(e_k)_{k \in \Z}$ be the standard basis. Then we have $|(U_j\psi)_k| = |\braket{U_j^\dagger e_k}{\psi}|$, and the vectors $U_j^\dagger e_k$ form a frame for $\ell^2(\Z)$. Hence, the estimate \eqref{eq:stable} fails for every $C > 0$.

Moreover, the number of measurement settings in Theorem \ref{thm:three} cannot be reduced to two. Indeed, we show in Proposition \ref{prop:two} that no two unitary operators on an infinite-dimensional space $L^2(X,\mu)$ determine pure states stably. In particular, this applies to the operators $\id$ and $U$ of Theorem \ref{thm:two}, and hence stability requires more measurements than uniqueness. Together with Theorems \ref{thm:two} and \ref{thm:three}, it follows that two is the minimal number of measurement settings for uniqueness, whereas three is the minimal number for stability.

\subsection{Lean verification}

Theorems \ref{thm:two} and \ref{thm:three} are Lean verified down to the standard axioms of mathematics, and the Lean code can be found in the accompanying repository \cite{LeanRepository}.

\section{Proof of \texorpdfstring{Theorem \ref{thm:two}\\}{Theorem 1} and further results}

The goal of this section is to prove Theorem \ref{thm:two}. We do so by means of an explicit formula that reconstructs a pure state $\psi$ from the outcome distributions $|\psi|^2$ and $|U\psi|^2$ (see Proposition \ref{prop:reconstruction}). The operator is first constructed for a model configuration space that consists of all infinite sequences of bits, and is then transferred to $L^2(X,\mu)$.

The transfer between two configuration spaces is the content of the following lemma. It is a consequence of the classification of separable $L^2$ spaces over non-atomic measure spaces \cite[Theorem 2.7.3]{MeyerNieberg1991}, and the details are given in Appendix \ref{app:transfer}.

\begin{lemma}\label{lem:transfer}
Let $(X,\mu)$ and $(Y,\lambda)$ be non-atomic measure spaces such that $L^2(X,\mu)$ and $L^2(Y,\lambda)$ are separable and nonzero. Then there exists a unitary operator $W : L^2(Y,\lambda) \to L^2(X,\mu)$ such that $|Wf| = W|f|$ for all $f \in L^2(Y,\lambda)$.
\end{lemma}

Now let $B = \{0,1\}^\N$ be the set of all sequences $\omega = (\omega_1,\omega_2,\dots)$ of bits, and let $\beta$ be the probability measure on $B$ for which the bits are independent and uniformly distributed. Then $(B,\beta)$ is non-atomic and $L^2(B,\beta)$ is separable. For $n \in \N$, we define the operators $R_n,F_n : L^2(B,\beta) \to L^2(B,\beta)$ via
$$
(R_nh)(\omega) = r_n(\omega)h(\omega), \quad (F_nh)(\omega) = h(\omega^{(n)}),
$$
where $r_n(\omega) = (-1)^{\omega_n}$ denotes the $n$-th Rademacher function, and where $\omega^{(n)}$ is obtained from $\omega$ by replacing the $n$-th coordinate $\omega_n$ by $1-\omega_n$. Both operators are unitary and self-adjoint, they satisfy $R_nF_n = -F_nR_n$, and they act on the $n$-th bit as Pauli operators \cite{NielsenChuang2010}.

We say that a function $g$ on $B$ \emph{depends only on the first $m$ bits} if $g(\omega) = g(\omega')$ for all $\omega,\omega' \in B$ with $\omega_i = \omega_i'$ for every $i \in \{1,\dots,m\}$. Next, let $(\chi_j)_{j \in \N}$ be an enumeration of all functions $g/\|g\|$, where $g \neq 0$ is a function on $B$ with values in $\Q+i\Q$ that depends only on the first $m$ bits for some $m \in \N$. This sequence is dense in the unit sphere of $L^2(B,\beta)$. Moreover, every $n \in \N$ has a unique representation $n = 2^{j-1}(2k-1)$ with $j,k \in \N$, in which case we write $n = n(j,k)$. For $n = n(j,k)$, we define $\eta_n = \chi_j$ if $\chi_j$ depends only on the first $n-1$ bits, and $\eta_n = 1$ otherwise. Thus, $\eta_n$ is a unit vector that depends only on the first $n-1$ bits, and we have $\eta_{n(j,k)} = \chi_j$ for all sufficiently large $k$. Further, we denote by $\Pi_n : L^2(B,\beta) \to L^2(B,\beta)$ the orthogonal projection onto $\eta_n$ in the first $n-1$ bits, which acts as the identity on the remaining bits. In particular, $\Pi_n$ commutes with $R_n$ and $F_n$.

Now fix $\varepsilon > 0$ and let $t_n = \varepsilon/n!$. Since the operator $\Pi_nR_nF_n$ is skew-adjoint, it follows that the operator
$$
G_n = \exp \bigl( \tfrac12 t_n \Pi_nR_nF_n \bigr)
$$
is unitary, and it satisfies $\|G_n-\id\| \leq t_n/2$. Consequently, the products $G_1G_2 \cdots G_N$ converge in operator norm as $N \to \infty$ to a unitary operator $V$ on $L^2(B,\beta)$ with $\|V-\id\| \leq \tfrac12 \sum_n t_n < \varepsilon$.

The factors $G_n$ are chosen such that the outcome densities $|h|^2$ and $|Vh|^2$ determine the numbers $|\braket{\chi_j}{h}|^2$. To see this, notice that every $h \in L^2(B,\beta)$ satisfies
$$
\int_B r_n \bigl( |Vh|^2-|h|^2 \bigr) \, d\beta = \braket{h}{(V^\dagger R_nV-R_n)h}.
$$
The factors $G_m$ with $m < n$ commute with $R_n$, the factors $G_m$ with $m > n$ are negligible because $\sum_{m>n} t_m \leq t_n/n$, and a direct computation for the $n$-th factor shows that
$$
\lim_{n \to \infty} \bigl\| t_n^{-1} \bigl( V^\dagger R_nV-R_n \bigr)-\Pi_nF_n \bigr\| = 0.
$$
Since $\Pi_nF_n$ converges strongly to the orthogonal projection onto $\chi_j$ as $n = n(j,k)$ tends to infinity, we obtain the following statement, which is proved in Appendix \ref{app:uniqueness}.

\begin{proposition}\label{prop:identity}
Let $h \in L^2(B,\beta)$ and $j \in \N$. Then, writing $n = n(j,k)$, we have
\begin{equation}\label{eq:identity}
|\braket{\chi_j}{h}|^2 = \lim_{k \to \infty} \frac1{t_n} \int_B r_n \bigl( |Vh|^2-|h|^2 \bigr) \, d\beta.
\end{equation}
\end{proposition}

The right-hand side of \eqref{eq:identity} depends only on the outcome densities $|h|^2$ and $|Vh|^2$, and we now use it to reconstruct the state. For $h \in L^2(B,\beta)$ and a function $v \neq 0$ on $B$ with values in $\Q+i\Q$ that depends only on the first $m$ bits for some $m \in \N$, we denote by $Q_h(v)$ the right-hand side of \eqref{eq:identity} multiplied by $\|v\|^2$, where $j \in \N$ is such that $\chi_j = v/\|v\|$. Moreover, we set $Q_h(0) = 0$. By Proposition \ref{prop:identity}, we have
$$
Q_h(v) = |\braket{v}{h}|^2.
$$
Further, let $(w_k)_{k \geq 0}$ be an enumeration of the Walsh functions $\prod_{m \in A} r_m$, where $A \subset \N$ is finite. The system $(w_k)_{k \geq 0}$ forms an orthonormal basis of $L^2(B,\beta)$. The following statement expresses $h$, up to a global phase, in terms of the numbers $Q_h(v)$.

\begin{proposition}\label{prop:reconstruction}
Let $h \in L^2(B,\beta)$ and let $p \geq 0$ be such that $Q_h(w_p) > 0$. Then the function
\begin{equation}\label{eq:reconstruction}
h_{\mathrm{rec}} = \frac1{4 \, Q_h(w_p)^{1/2}} \sum_{k \geq 0} \Bigl( \sum_{\ell=0}^3 i^\ell \, Q_h(w_p+i^\ell w_k) \Bigr) w_k
\end{equation}
satisfies $h_{\mathrm{rec}} = e^{i\theta}h$ for some $\theta \in \R$.
\end{proposition}

Proposition \ref{prop:reconstruction} follows from the polarization identity $\sum_{\ell=0}^3 i^\ell |a+i^{-\ell}b|^2 = 4\overline{a}b$, which is a standard tool in phase retrieval \cite{AlexeevBandeiraFickusMixon2014}.

We are now prepared to prove Theorem \ref{thm:two}. We first show that the operators $\id$ and $V$ on $L^2(B,\beta)$ are informationally complete with respect to pure states. To do so, let $h,g \in L^2(B,\beta)$ be such that $|h| = |g|$ and $|Vh| = |Vg|$. If $h = 0$, then $g = 0$. Otherwise, since $(w_k)_{k \geq 0}$ is an orthonormal basis, there exists $p \geq 0$ with $Q_h(w_p) > 0$. As $Q_h(v)$ depends only on $|h|$ and $|Vh|$, we have $Q_g = Q_h$, so that the right-hand side of \eqref{eq:reconstruction} is the same for $g$ and $h$. By Proposition \ref{prop:reconstruction}, it follows that $g = e^{i\theta}h$ for some $\theta \in \R$.

It remains to transfer this property from $L^2(B,\beta)$ to $L^2(X,\mu)$. To that end, let $W : L^2(B,\beta) \to L^2(X,\mu)$ be a unitary operator as in Lemma \ref{lem:transfer}, where we may assume that $L^2(X,\mu) \neq \{0\}$, and define $U = WVW^{-1}$. Then we have $\|U-\id\| = \|V-\id\| < \varepsilon$, and every $\psi \in L^2(X,\mu)$ satisfies $|\psi| = W|W^{-1}\psi|$ and $|U\psi| = W|VW^{-1}\psi|$. Therefore, $\id$ and $U$ are informationally complete with respect to pure states, which completes the proof of Theorem \ref{thm:two}. Moreover, for $h = W^{-1}\psi$ the function $Wh_{\mathrm{rec}}$ reconstructs $\psi$ up to a global phase from the outcome densities $|\psi|^2$ and $|U\psi|^2$.

We conclude this section by highlighting that the assumption on $(X,\mu)$ being non-atomic cannot be omitted in Theorem \ref{thm:two}. Recall that a measurable set $A \subseteq X$ with $\mu(A) > 0$ is called an \emph{atom} if $A$ is not the union of two disjoint measurable sets of positive measure. The proof of the following statement is given in Appendix \ref{app:atom}.

\begin{proposition}\label{prop:atom}
Let $(X,\mu)$ be a measure space that has an atom of finite measure, and suppose that $L^2(X,\mu)$ has dimension at least two. Then no two unitary operators on $L^2(X,\mu)$ are informationally complete with respect to pure states.
\end{proposition}

\section{Proof of \texorpdfstring{Theorem \ref{thm:three}\\}{Theorem 2} and further results}

The goal of this section is to prove Theorem \ref{thm:three}. This section also contains a result of independent interest, namely the fact that two measurement settings never determine pure states stably (Proposition \ref{prop:two}).

The first step of the proof is the following reduction to orthogonal states. It is based on the proof of \cite[Theorem 3.10]{FreemanOikhbergPineauTaylor2024} (see also \cite[Remark 3.11]{FreemanOikhbergPineauTaylor2024}), and we prove it in Appendix \ref{app:orthogonal}.

\begin{lemma}\label{lem:orthogonal}
Let $(X,\mu)$ be a measure space, let $U_1,\dots,U_m$ be unitary operators on $L^2(X,\mu)$ and let $C > 0$. If \eqref{eq:stable} holds for all $\psi,\varphi \in L^2(X,\mu)$ with $\braket\varphi\psi = 0$, then \eqref{eq:stable} holds for all $\psi,\varphi \in L^2(X,\mu)$.
\end{lemma}

The second step is a lower bound on one particular configuration space. Let $(\Omega,\Prob)$ be a probability space whose $\sigma$-algebra is generated by a sequence $\mathbf{B} = (B_1,B_2,\dots)$ of independent real Brownian motions on $[0,1]$. Since $B_1(1)$ has a continuous distribution, $(\Omega,\Prob)$ is non-atomic \cite[Proposition A.31]{FoellmerSchied2016}. Moreover, the space $L^2(\Omega,\Prob)$ is separable \cite[Section 1.1]{Nualart2006}.

\begin{proposition}\label{prop:angular}
There exist unitary operators $\mathcal{U}_1,\mathcal{U}_2,\mathcal{U}_3$ on $L^2(\Omega,\Prob)$ and a constant $c > 0$ such that all orthonormal $\psi,\varphi \in L^2(\Omega,\Prob)$ satisfy
\begin{equation}\label{eq:angular}
\max_{1 \leq i \leq 3} \E \bigl| |\mathcal{U}_i\psi|^2-|\mathcal{U}_i\varphi|^2 \bigr| \geq c.
\end{equation}
\end{proposition}

The operators $\mathcal{U}_1,\mathcal{U}_2,\mathcal{U}_3$ in the previous proposition are defined in Appendix \ref{app:construction}, and the estimate \eqref{eq:angular} is proved in Appendix \ref{app:angular}. The idea is as follows. By It\^o's representation theorem \cite[Chapter 1]{Nualart2006}, every $F \in L^2(\Omega,\Prob)$ can be written as $F = \E F+\sum_n \int_0^1 \phi_n(t) \, dB_n(t)$, where $\phi_n(t)$ is a function on $\Omega$ that depends only on the Brownian motions up to time $t$. We call the sequence $\phi(t) = (\phi_1(t),\phi_2(t),\dots)$ the \emph{coefficients} of $F$ at time $t$. For every $i \in \{1,2,3\}$, the function $\mathcal{U}_iF$ has the same mean as $F$, and its coefficients at time $t$ are $\Phi_{i,t}\phi(t)$, where $\Phi_{i,t}$ is a unitary operator on the space of all coefficients at time $t$. The definition of $\Phi_{i,t}$ involves the action of $\mathcal{U}_i$ on functions that depend only on the Brownian motions before time $t$. Thus, $\mathcal{U}_i$ is defined recursively in time.

The three operators $\Phi_{1,t},\Phi_{2,t},\Phi_{3,t}$ are defined in terms of one decomposition of the coefficients at time $t$ into several vectors, among them three pairs $(u_j,v_j)$ with $j \in \{1,2,3\}$. For every cyclic permutation $(j,k,\ell)$ of $(1,2,3)$, the operators $\Phi_{j,t},\Phi_{k,t},\Phi_{\ell,t}$ map the vectors
$$
v_j, \quad -\tfrac{\sqrt3}2u_j+\tfrac12v_j, \quad \tfrac{\sqrt3}2u_j+\tfrac12v_j,
$$
respectively, to \emph{deterministic} coefficients, i.e., to coefficients that are constant on $\Omega$. In contrast, $\Phi_{j,t}$ maps $u_j$ to coefficients with mean zero. Notice that $u_j$ enters the second and the third of the displayed vectors with total weight $\frac34+\frac34 = \frac32$.

To prove \eqref{eq:angular}, we suppose by contradiction that there exist orthonormal $\psi,\varphi \in L^2(\Omega,\Prob)$ for which the left-hand side of \eqref{eq:angular} is arbitrarily small. Multiplying the functions $|\mathcal{U}_i\psi|^2-|\mathcal{U}_i\varphi|^2$ by products of stochastic integrals over disjoint time intervals and taking expectations, we bound the part of $\ket\psi\bra\psi-\ket\varphi\bra\varphi$ that acts on the vectors which $\Phi_{i,t}$ maps to deterministic coefficients by the part that acts on $u_i$. This bound holds in trace norm, up to errors that are small or can be absorbed. Since the weight $\frac32$ is larger than one, summing these bounds over $i$ shows that all of these parts are small. We then show that this contradicts the orthonormality of $\psi$ and $\varphi$, and hence \eqref{eq:angular} holds.

We are now prepared to prove Theorem \ref{thm:three}. We first show that \eqref{eq:stable} holds for $\mathcal{U}_1,\mathcal{U}_2,\mathcal{U}_3$ with $C = 4\sqrt2/c$. By Lemma \ref{lem:orthogonal}, homogeneity and symmetry, it suffices to consider $\psi,\varphi \in L^2(\Omega,\Prob)$ with $\braket\varphi\psi = 0$ and $\|\varphi\| \leq \|\psi\| = 1$. Let $\Delta$ be the maximum on the right-hand side of \eqref{eq:stable}, and let $\varphi'$ be a unit vector with $\braket{\varphi'}{\psi} = 0$ and $\varphi = \|\varphi\|\varphi'$. Since the operators $\mathcal{U}_i$ are unitary, we have $1-\|\varphi\| \leq \Delta$, and hence $\| \, |\mathcal{U}_i\psi|-|\mathcal{U}_i\varphi'| \, \| \leq 2\Delta$ for every $i$. Therefore, \eqref{eq:angular} and the Cauchy-Schwarz inequality give
$$
c \leq \max_{1 \leq i \leq 3} \E \bigl| |\mathcal{U}_i\psi|^2-|\mathcal{U}_i\varphi'|^2 \bigr| \leq 4\Delta.
$$
As $d(\psi,\varphi)^2 = 1+\|\varphi\|^2 \leq 2$, we obtain $d(\psi,\varphi) \leq \sqrt2 \leq (4\sqrt2/c)\Delta$, as claimed.

The operators $\mathcal{U}_i\mathcal{U}_1^{-1}$ satisfy \eqref{eq:stable} with the same constant, so that we may assume that $\mathcal{U}_1 = \id$. As in the proof of Theorem \ref{thm:two}, we use Lemma \ref{lem:transfer} to transfer this estimate to $L^2(X,\mu)$, which gives Theorem \ref{thm:three}.

We conclude this section by showing that the number of measurement settings in Theorem \ref{thm:three} cannot be reduced to two, which is a consequence of the following statement. Its proof is given in Appendix \ref{app:twosettings}.

\begin{proposition}\label{prop:two}
Let $(X,\mu)$ be a measure space such that $L^2(X,\mu)$ is infinite-dimensional, and let $U_1,U_2$ be unitary operators on $L^2(X,\mu)$. Then for every $\delta > 0$ there exist normalized $\psi,\varphi \in L^2(X,\mu)$ with $\braket\varphi\psi = 0$ such that $|U_1\psi| = |U_1\varphi|$ and $\| \, |U_2\psi|-|U_2\varphi| \, \| < \delta$.
\end{proposition}

Since orthogonal normalized states satisfy $d(\psi,\varphi) = \sqrt2$, Proposition \ref{prop:two} shows that the estimate \eqref{eq:stable} fails for every pair of unitary operators on an infinite-dimensional space $L^2(X,\mu)$.

\section{Acknowledgments}

Parts of this work were done during the workshop ``Phase Retrieval: Connecting Theory and Applications'' at RWTH Aachen University (September 21--25, 2026), and the authors thank the organizers and RWTH Aachen University for their hospitality. L.L.~is grateful to the Azrieli Foundation for the award of an Azrieli Fellowship and acknowledges the support of this research by ISF Grant No.~854/25.

\section{Data availability}

No data was created or analyzed in this study.

\section{AI use disclosure}

During the development and Lean verification of the results, the following AI tools were used: GPT-5.6 Sol, GPT-6 Astra, GPT-6.2 Astra, and GPT-6.3 Astra (OpenAI) as well as Claude Fable 5.2 (Anthropic). The authors directed every use of these tools, verified all outputs, and take full responsibility for the content of this Letter.

\section*{End Matter}

\appendix

\setcounter{secnumdepth}{1}

\section{Proof of \texorpdfstring{Lemma \ref{lem:transfer}}{Lemma 1}}\label{app:transfer}

\begin{proof}
We denote by $L^2_\R(X,\mu)$ the set of all real-valued functions in $L^2(X,\mu)$. Since $(X,\mu)$ is non-atomic, the lattice $L^2_\R(X,\mu)$ has no atoms. By \cite[Theorem 2.7.3]{MeyerNieberg1991}, both $L^2_\R(X,\mu)$ and $L^2_\R(Y,\lambda)$ are lattice isometric to $L^2_\R(0,1)$. Thus, there exists a surjective linear isometry $W_\R : L^2_\R(Y,\lambda) \to L^2_\R(X,\mu)$ that preserves the lattice operations, and the complexification $W(u+iv) = W_\R u+iW_\R v$ of $W_\R$ is a unitary operator from $L^2(Y,\lambda)$ onto $L^2(X,\mu)$.

Now let $f \in L^2(Y,\lambda)$ and observe that $|f| = \sup_{\theta \in 2\pi\Q} \re(e^{i\theta}f)$. Since $W_\R$ preserves suprema and satisfies $W_\R \re(e^{i\theta}f) = \re(e^{i\theta}Wf)$ for every $\theta \in \R$, we obtain
$$
W|f| = \sup_{\theta \in 2\pi\Q} \re(e^{i\theta}Wf) = |Wf|,
$$
which completes the proof.
\end{proof}

\section{Proof of \texorpdfstring{Proposition \ref{prop:identity}}{Proposition 1}}\label{app:uniqueness}

We start by fixing the notation. For $n \in \N$, we write $\omega \in B$ as $\omega = (\sigma,\tau)$, where $\sigma \in \{0,1\}^{n-1}$ consists of the first $n-1$ bits of $\omega$ and $\tau$ consists of the remaining bits. Since $\eta_n$ depends only on the first $n-1$ bits, we regard $\eta_n$ as a function of $\sigma$, and the projection $\Pi_n$ is given by
\begin{equation}\label{eq:projection}
(\Pi_nh)(\sigma,\tau) = \frac{\eta_n(\sigma)}{2^{n-1}} \sum_{\sigma'} \overline{\eta_n(\sigma')} \, h(\sigma',\tau),
\end{equation}
where the sum runs over all $\sigma' \in \{0,1\}^{n-1}$. Since $\eta_n$ is a unit vector, a direct computation shows that $\Pi_n$ is an orthogonal projection. Moreover, the operators $F_n$ and $R_m$ with $m \geq n$ act only on $\tau$, which implies that
\begin{equation}\label{eq:commute}
\Pi_nF_n = F_n\Pi_n, \quad \Pi_nR_m = R_m\Pi_n, \quad m \geq n.
\end{equation}
Finally, we define $J_n = \Pi_nR_nF_n$, so that $G_n = \exp(\tfrac12t_nJ_n)$, and we denote by $V_N = G_1G_2 \cdots G_N$ the partial products of the operators $G_n$, where $V_0 = \id$.

\begin{proof}[Proof of Proposition \ref{prop:identity}]
\textbf{Step 1. The $n$-th factor.} We show that every $n \in \N$ satisfies
\begin{equation}\label{eq:factor}
\begin{split}
G_n^\dagger R_nG_n &= R_n+\sin(t_n) \, \Pi_nF_n \\
&\quad -(1-\cos t_n) \, \Pi_nR_n.
\end{split}
\end{equation}
To do so, recall that $R_n$ and $F_n$ are unitary and self-adjoint with $R_nF_n = -F_nR_n$. Together with \eqref{eq:commute}, a direct computation shows that
$$
J_n^\dagger = -J_n, \quad J_n^2 = -\Pi_n, \quad R_nJ_n = -J_nR_n = \Pi_nF_n.
$$
The first two identities give $J_n^{2k} = (-1)^k\Pi_n$ and $J_n^{2k-1} = (-1)^{k-1}J_n$ for every $k \in \N$, and inserting this into the exponential series shows that every $s \in \R$ satisfies
$$
\exp(sJ_n) = \id+\sin(s) \, J_n-(1-\cos s) \, \Pi_n.
$$
Since $R_n$ commutes with $\Pi_n$ and anticommutes with $J_n$, it follows that $R_n\exp(sJ_n) = \exp(-sJ_n)R_n$. Applying this with $s = t_n/2$ and using $G_n^\dagger = \exp(-\tfrac12t_nJ_n)$, we obtain
$$
\begin{aligned}
G_n^\dagger R_nG_n &= \exp(-t_nJ_n)R_n \\
&= R_n-\sin(t_n) \, J_nR_n-(1-\cos t_n) \, \Pi_nR_n,
\end{aligned}
$$
and \eqref{eq:factor} follows from $J_nR_n = -\Pi_nF_n$.

\smallskip
\textbf{Step 2. The factors $G_m$ with $m < n$.} Let $m,n \in \N$ with $m < n$. The operator $R_n$ commutes with $\Pi_m$ by \eqref{eq:commute}, and it commutes with $R_m$ and $F_m$, since the function $r_n$ does not depend on the $m$-th bit. Hence, $R_n$ commutes with $J_m$ and therefore with $G_m$. Since $V_n = G_1 \cdots G_{n-1}G_n$ and since the operators $G_1,\dots,G_{n-1}$ are unitary, it follows that
\begin{equation}\label{eq:head}
V_n^\dagger R_nV_n = G_n^\dagger R_nG_n.
\end{equation}

\smallskip
\textbf{Step 3. The factors $G_m$ with $m > n$.} We show that every $n \in \N$ satisfies
\begin{equation}\label{eq:tail}
\bigl\| V^\dagger R_nV-V_n^\dagger R_nV_n \bigr\| \leq \frac{t_n}{n}.
\end{equation}
To do so, let $m \in \N$. Since $J_m$ is skew-adjoint with $\|J_m\| \leq 1$, the operators $\exp(sJ_m)$ with $s \in \R$ are unitary, and the identity
$$
G_m-\id = \int_0^{t_m/2} J_m\exp(sJ_m) \, ds
$$
gives $\|G_m-\id\| \leq t_m/2$. As $V_{m-1}$ is unitary, we have $\|V_m-V_{m-1}\| = \|G_m-\id\| \leq t_m/2$. Summing over all $m > n$ and using the bound $n!/m! \leq (n+1)^{-(m-n)}$, we obtain
$$
\|V-V_n\| \leq \frac12 \sum_{m>n} t_m \leq \frac{t_n}2 \sum_{\ell \in \N} (n+1)^{-\ell} = \frac{t_n}{2n}.
$$
Now \eqref{eq:tail} follows from the identity
$$
\begin{aligned}
&V^\dagger R_nV-V_n^\dagger R_nV_n \\
&\quad = (V-V_n)^\dagger R_nV+V_n^\dagger R_n(V-V_n),
\end{aligned}
$$
since $R_n$, $V$ and $V_n$ are unitary.

\smallskip
\textbf{Step 4. The operator limit.} Combining \eqref{eq:factor}, \eqref{eq:head} and \eqref{eq:tail}, we obtain for every $n \in \N$ the estimate
$$
\begin{aligned}
&\bigl\| t_n^{-1} \bigl( V^\dagger R_nV-R_n \bigr)-\Pi_nF_n \bigr\| \\
&\quad \leq \frac1n+\Bigl| \frac{\sin t_n}{t_n}-1 \Bigr|+\frac{1-\cos t_n}{t_n}.
\end{aligned}
$$
Since $t_n \to 0$, the right-hand side tends to zero as $n \to \infty$, and hence
\begin{equation}\label{eq:oplimit}
\lim_{n \to \infty} \bigl\| t_n^{-1} \bigl( V^\dagger R_nV-R_n \bigr)-\Pi_nF_n \bigr\| = 0.
\end{equation}

\smallskip
\textbf{Step 5. The strong limit.} Fix $j \in \N$ and write $n = n(j,k)$. We show that every $h \in L^2(B,\beta)$ satisfies
\begin{equation}\label{eq:stronglimit}
\lim_{k \to \infty} \Pi_nF_nh = \braket{\chi_j}{h} \, \chi_j.
\end{equation}
First, suppose that $h$ depends only on the first $M$ bits for some $M \in \N$, and let $m \in \N$ be such that $\chi_j$ depends only on the first $m$ bits. If $k$ is so large that $n-1 \geq \max\{m,M\}$, then we have $\eta_n = \chi_j$ and $F_nh = h$, and \eqref{eq:projection} gives
$$
\begin{aligned}
(\Pi_nF_nh)(\sigma,\tau) &= \frac{\chi_j(\sigma)}{2^{n-1}} \sum_{\sigma'} \overline{\chi_j(\sigma')} \, h(\sigma') \\
&= \braket{\chi_j}{h} \, \chi_j(\sigma),
\end{aligned}
$$
where the last equality holds since $\overline{\chi_j}h$ depends only on the first $n-1$ bits. Thus, we have $\Pi_nF_nh = \braket{\chi_j}{h}\chi_j$ for all sufficiently large $k$.

Now let $h \in L^2(B,\beta)$ be arbitrary. Every finite linear combination of Walsh functions depends only on the first $M$ bits for some $M \in \N$, and these linear combinations are dense in $L^2(B,\beta)$, since the Walsh functions form an orthonormal basis. As $\|\Pi_nF_n\| \leq 1$ for every $n \in \N$, the limit \eqref{eq:stronglimit} therefore extends from these linear combinations to $h$.

\smallskip
\textbf{Step 6. Conclusion.} Let $h \in L^2(B,\beta)$ and $j \in \N$, and write $n = n(j,k)$. Since $R_n$ is the multiplication by $r_n$, we have
$$
\frac1{t_n} \int_B r_n \bigl( |Vh|^2-|h|^2 \bigr) \, d\beta = \braket{h}{t_n^{-1}(V^\dagger R_nV-R_n)h}.
$$
Since $n \to \infty$ as $k \to \infty$, it follows from \eqref{eq:oplimit} that the difference of the right-hand side and $\braket{h}{\Pi_nF_nh}$ tends to zero as $k \to \infty$. Moreover, \eqref{eq:stronglimit} shows that $\braket{h}{\Pi_nF_nh}$ converges to $\braket{h}{\chi_j}\braket{\chi_j}{h} = |\braket{\chi_j}{h}|^2$, which proves \eqref{eq:identity}.
\end{proof}

\section{Proof of \texorpdfstring{Proposition \ref{prop:atom}}{Proposition 3}}\label{app:atom}

\begin{proof}
We first show that it suffices to prove the following claim: for every unitary operator $U$ on $L^2(X,\mu)$ there exist $\psi,\varphi \in L^2(X,\mu)$ with $|\psi| = |\varphi|$ and $|U\psi| = |U\varphi|$ such that $\varphi \neq e^{i\theta}\psi$ for every $\theta \in \R$. Indeed, if $U_1,U_2$ are unitary operators on $L^2(X,\mu)$ and if $\psi,\varphi$ are such functions for $U = U_2U_1^\dagger$, then the functions $U_1^\dagger\psi$ and $U_1^\dagger\varphi$ show that $U_1,U_2$ are not informationally complete with respect to pure states.

To prove the claim, let $A \subseteq X$ be an atom with $\mu(A) < \infty$, and define the unit vectors $e = \mu(A)^{-1/2}\ind_A$ and $g = Ue$. Since every measurable function is constant almost everywhere on $A$, a function $f \in L^2(X,\mu)$ vanishes almost everywhere on $A$ if and only if $\braket{e}{f} = 0$. We start by showing that there exists $f \in L^2(X,\mu)$ such that
\begin{equation}\label{eq:atom}
f \neq 0, \quad \braket{e}{f} = 0, \quad \re \bigl( \overline{g} \, Uf \bigr) = 0,
\end{equation}
where the last identity holds almost everywhere. To do so, we distinguish two cases.

\textit{Case 1.} Suppose that there exists a measurable set $E \subseteq X$ such that $a = \int_E |g|^2 \, d\mu$ satisfies $0 < a < 1$. Define the real-valued function $\rho = a^{-1}\ind_E-(1-a)^{-1}\ind_{X \setminus E}$ and let $f = U^\dagger(i\rho g)$. Since $\rho$ has no zeros, we have $f \neq 0$, and the function $\overline{g} \, Uf = i\rho|g|^2$ takes values in $i\R$. Moreover, since $U$ is unitary and $\int_{X \setminus E} |g|^2 \, d\mu = 1-a$, we have
$$
\braket{e}{f} = \braket{g}{Uf} = i \int_X \rho|g|^2 \, d\mu = 0.
$$
Hence, $f$ satisfies \eqref{eq:atom}.

\textit{Case 2.} Suppose that $\int_E |g|^2 \, d\mu \in \{0,1\}$ for every measurable set $E \subseteq X$. Then the set $S = \{g \neq 0\}$ is an atom. Indeed, we have $\mu(S) > 0$, and if $S$ were the union of two disjoint measurable sets $S_1,S_2$ of positive measure, then $\int_{S_1} |g|^2 \, d\mu$ and $\int_{S_2} |g|^2 \, d\mu$ would be positive numbers with sum $1$, which is impossible. Since $L^2(X,\mu)$ has dimension at least two, there exists $f \in L^2(X,\mu)$ with $f \neq 0$ and $\braket{e}{f} = 0$. Both $g$ and $Uf$ are constant almost everywhere on the atom $S$, and since $U$ is unitary, we have
$$
\int_S \overline{g} \, Uf \, d\mu = \braket{g}{Uf} = \braket{e}{f} = 0.
$$
As $g$ does not vanish on $S$, it follows that $Uf = 0$ almost everywhere on $S$, and therefore $\overline{g} \, Uf = 0$ almost everywhere on $X$. Hence, $f$ satisfies \eqref{eq:atom}.

Now let $f$ be as in \eqref{eq:atom}, and define $\psi = f+e$ and $\varphi = f-e$. Since $f$ vanishes almost everywhere on $A$ and $e$ vanishes outside of $A$, we have $|\psi| = |\varphi|$. Moreover, all $z,w \in \C$ satisfy $|z+w|^2-|z-w|^2 = 4\re(\overline{w}z)$, and applying this identity pointwise with $z = Uf$ and $w = g$ gives $|U\psi| = |U\varphi|$.

It remains to show that $\varphi \neq e^{i\theta}\psi$ for every $\theta \in \R$. Suppose by contradiction that $\varphi = e^{i\theta}\psi$ for some $\theta \in \R$. On $A$ this identity reads $-e = e^{i\theta}e$, which gives $e^{i\theta} = -1$. Outside of $A$ it therefore reads $f = -f$. Hence, $f$ vanishes almost everywhere on $X$, which contradicts \eqref{eq:atom}.
\end{proof}

\section{Proof of \texorpdfstring{Lemma \ref{lem:orthogonal}}{Lemma 2}}\label{app:orthogonal}

\begin{proof}
Let $\psi,\varphi \in L^2(X,\mu)$ with $d(\psi,\varphi) > 0$. Neither side of \eqref{eq:stable} changes if $\varphi$ is multiplied by a unimodular constant. Thus, we may assume that $\braket\varphi\psi \geq 0$, in which case expanding $\|\psi-e^{i\theta}\varphi\|^2$ shows that $d(\psi,\varphi) = \|\psi-\varphi\|$.

Define $h = \psi-\varphi$ and $s = \psi+\varphi$. Then we have $\|s\|^2-\|h\|^2 = 4\braket\varphi\psi \geq 0$, and hence the number $\lambda = \|h\|/\|s\|$ satisfies $0 < \lambda \leq 1$. Further, define
$$
u = \tfrac12(\lambda s+h), \quad v = \tfrac12(\lambda s-h).
$$
Since $\braket{s}{h} = \|\psi\|^2-\|\varphi\|^2$ is real, we have $4\braket{v}{u} = \lambda^2\|s\|^2-\|h\|^2 = 0$. Thus, $u$ and $v$ are orthogonal, and it follows that
\begin{equation}\label{eq:same-distance}
d(u,v)^2 = \|u\|^2+\|v\|^2 = \|u-v\|^2 = d(\psi,\varphi)^2.
\end{equation}

Next, we show that all $z,w \in \C$ satisfy
\begin{equation}\label{eq:scalar}
\bigl| |\lambda z+w|-|\lambda z-w| \bigr| \leq \bigl| |z+w|-|z-w| \bigr|.
\end{equation}
To do so, we make use of the identity $|\lambda z+w|^2-|\lambda z-w|^2 = 4\lambda \re(z\overline{w})$. It shows that both sides of \eqref{eq:scalar} vanish if $\re(z\overline{w}) = 0$, and that otherwise \eqref{eq:scalar} is equivalent to
$$
|\lambda z+\lambda w|+|\lambda z-\lambda w| \leq |\lambda z+w|+|\lambda z-w|.
$$
The latter inequality holds, since the function $\tau \mapsto |\lambda z+\tau w|+|\lambda z-\tau w|$ is convex and even, and therefore nondecreasing on $[0,\infty)$.

Finally, let $j \in \{1,\dots,m\}$. We have $2U_j\psi = U_js+U_jh$ and $2U_j\varphi = U_js-U_jh$ as well as $2U_ju = \lambda U_js+U_jh$ and $2U_jv = \lambda U_js-U_jh$. Hence, applying \eqref{eq:scalar} pointwise with $z = U_js$ and $w = U_jh$ gives
$$
\bigl| |U_ju|-|U_jv| \bigr| \leq \bigl| |U_j\psi|-|U_j\varphi| \bigr|.
$$
Since $u$ and $v$ are orthogonal, the estimate \eqref{eq:stable} holds for $u$ and $v$ by assumption, and together with \eqref{eq:same-distance} we obtain
$$
\begin{aligned}
d(\psi,\varphi) = d(u,v) &\leq C \max_{1 \leq j \leq m} \bigl\| \, |U_ju|-|U_jv| \, \bigr\| \\
&\leq C \max_{1 \leq j \leq m} \bigl\| \, |U_j\psi|-|U_j\varphi| \, \bigr\|,
\end{aligned}
$$
which completes the proof.
\end{proof}

\section{The operators in \texorpdfstring{Proposition \ref{prop:angular}}{Proposition 4}}\label{app:construction}

In this appendix, we construct the unitary operators $\mathcal{U}_1,\mathcal{U}_2,\mathcal{U}_3$ of Proposition \ref{prop:angular}.

\smallskip

\textbf{Step 1. Notation.} Recall that the $\sigma$-algebra of $(\Omega,\Prob)$ is generated by a sequence $\mathbf{B} = (B_1,B_2,\dots)$ of independent real Brownian motions on $[0,1]$. We denote by $\mathcal{K}$ the real Hilbert space of all square-summable real sequences. In the following, all tensor products are tensor products of Hilbert spaces, and the tensor product of a real and a complex Hilbert space is complex. For $t \in [0,1]$, let $\mathcal{F}_t$ be the completed $\sigma$-algebra generated by the Brownian motions $B_1,B_2,\dots$ up to time $t$, let $L^2(\mathcal{F}_t)$ be the space of all $\mathcal{F}_t$-measurable functions in $L^2(\Omega,\Prob)$, and let $L^2_0(\mathcal{F}_t)$ be the subspace of all functions with mean zero. Moreover, let $\mathcal{X}_t = \mathcal{K} \otimes L^2(\mathcal{F}_t)$, which is the space of all square-summable sequences in $L^2(\mathcal{F}_t)$. For a square-integrable function $\phi = (\phi_1,\phi_2,\dots)$ on $(0,1)$ with $\phi(t) \in \mathcal{X}_t$ for almost every $t$, we define
$$
\int_0^1 \phi(t) \cdot d\mathbf{B}(t) = \sum_{n=1}^\infty \int_0^1 \phi_n(t) \, dB_n(t),
$$
where the right-hand side is the sum of the It\^o integrals of the components of $\phi$. The map $\phi \mapsto \int_0^1 \phi(t) \cdot d\mathbf{B}(t)$ is an isometry from the space of all such functions $\phi$, which is a closed subspace of $L^2((0,1);\mathcal{X}_1)$, into $L^2(\Omega,\Prob)$, and every $F \in L^2(\mathcal{F}_t)$ has a unique representation $F = \E F+\int_0^t \phi(s) \cdot d\mathbf{B}(s)$ \cite[Chapter 1]{Nualart2006}. We call $\phi(s)$ the coefficients of $F$, and we call the elements of $\mathcal{K} \otimes \C$ \emph{deterministic} coefficients.

Recall that $L^2(\Omega,\Prob)$ is the orthogonal sum of the Wiener chaoses of order $m \geq 0$ \cite[Chapter 1]{Nualart2006}. The chaos of order zero consists of the constants, and the coefficients of an element of the chaos of order $m+1$ belong to the chaos of order $m$. We say that $F$ has order at most $m$ if its components in the chaoses of order greater than $m$ vanish, and we use the same notion for elements of $\mathcal{X}_t$ and similar spaces.

We fix a decomposition of $\mathcal{K}$ into infinite-dimensional orthogonal subspaces,
$$
\mathcal{K} = \mathcal{A} \oplus \mathcal{B} \oplus \mathcal{D}_1 \oplus \mathcal{D}_2 \oplus \mathcal{D}_3,
$$
and we identify each $\mathcal{D}_j$ with $\mathcal{A} \otimes L^2((0,1);\mathcal{K})$ by means of a unitary operator. Further, let $(a_n)_{n \in \N}$ be an orthonormal basis of $\mathcal{A}$ and let $\mathcal{A}_\pm$ be the closed subspace of $\mathcal{A} \otimes \C$ that is spanned by the vectors $a_{2n-1} \pm ia_{2n}$. Then $\mathcal{A} \otimes \C$ is the orthogonal sum of $\mathcal{A}_+$ and $\mathcal{A}_-$, and complex conjugation interchanges the two subspaces. We define $\mathcal{B}_\pm$ in the same way.

\smallskip

\textbf{Step 2. Decomposition of the coefficients.} For $t \in (0,1)$, we define the space
$$
\begin{aligned}
\mathcal{Y}_t = \bigl\{ &u \in \mathcal{A} \otimes L^2((0,t);\mathcal{X}_t) : \\
&u(s) \in \mathcal{A} \otimes \mathcal{X}_s \text{ for a.e. } s \in (0,t) \bigr\}.
\end{aligned}
$$
Further, let $\mathcal{G}$ be an infinite-dimensional separable complex Hilbert space. For every $t \in (0,1)$ we choose a unitary operator from $\mathcal{X}_t$ onto $\mathcal{G}^3 \oplus (\C^2 \otimes \mathcal{Y}_t)^3$, and we denote the components of the image of $z \in \mathcal{X}_t$ by $P_jz \in \mathcal{G}$ and $(u_j,v_j) \in \C^2 \otimes \mathcal{Y}_t$ with $j \in \{1,2,3\}$. By the theory of measurable fields of Hilbert spaces \cite[Part II, Chapter 1]{Dixmier1981}, these operators can be chosen such that they depend measurably on $t$. Moreover, choosing them separately for the chaos of each order, we can achieve that $u_j(s)$ and $v_j(s)$ have order at most $m$ whenever $z$ has order at most $m$. For every cyclic permutation $(j,k,\ell)$ of $(1,2,3)$, we define
\begin{equation}\label{eq:rows}
\begin{aligned}
T_{jj}z &= u_j, & S_{jj}z &= v_j, \\
T_{kj}z &= \tfrac12u_j+\tfrac{\sqrt3}2v_j, & S_{kj}z &= -\tfrac{\sqrt3}2u_j+\tfrac12v_j, \\
T_{\ell j}z &= \tfrac12u_j-\tfrac{\sqrt3}2v_j, & S_{\ell j}z &= \tfrac{\sqrt3}2u_j+\tfrac12v_j.
\end{aligned}
\end{equation}
Next, for $\{i,j,k\} = \{1,2,3\}$ we let
$$
L_iz = (S_{i1}z,S_{i2}z,S_{i3}z,P_jz,P_kz) \in \mathcal{L}_t = \mathcal{Y}_t^3 \oplus \mathcal{G}^2.
$$
Since $(T_{ij}z,S_{ij}z)$ arises from $(u_j,v_j)$ by an orthogonal matrix, the map $z \mapsto (T_{i1}z,T_{i2}z,T_{i3}z,L_iz,P_iz)$ is unitary. Further, for $i \neq k$ the coefficient vectors of $S_{ij}$ and $S_{kj}$ in \eqref{eq:rows} are unit vectors in $\R^2$ with inner product $\pm\frac12$, and every $P_jz$ is a component of $L_iz$ or $L_kz$. This implies the estimate
\begin{equation}\label{eq:pair}
\|L_iz\|^2+\|L_kz\|^2 \geq \tfrac12\|z\|^2, \quad i \neq k.
\end{equation}

\smallskip

\textbf{Step 3. The operators.} Let $\gamma \in (0,\pi/2)$ be such that $\sin\gamma = 1/100$, and let $J_t : \mathcal{L}_t \to \mathcal{A}_+$ and $J_t' : \mathcal{L}_t \to \mathcal{B}_+$ be unitary operators that depend measurably on $t$. Further, let $\mathcal{U}$ be a unitary operator on $L^2(\Omega,\Prob)$ that commutes with the conditional expectations given $\mathcal{F}_t$ for every $t$, and for $u \in \mathcal{Y}_t$ let $\mathcal{U}u \in \mathcal{Y}_t$ be the function that arises from $u$ by applying $\mathcal{U}$ to the factors $L^2(\mathcal{F}_s)$. For $i \in \{1,2,3\}$ and $z \in \mathcal{X}_t$ we define $\Phi_{i,t}z$ as the sum of the following terms.
\begin{enumerate}
\item[(i)] The element $\int_0^t (\mathcal{U}T_{ii}z)(s) \cdot d\mathbf{B}(s)$ of $\mathcal{A} \otimes L^2_0(\mathcal{F}_t)$.
\item[(ii)] For every $j \neq i$, the element $\mathcal{U}T_{ij}z$ of $\mathcal{Y}_t$, which we regard as a subspace of $\mathcal{D}_j \otimes L^2(\mathcal{F}_t)$.
\item[(iii)] The element $\cos\gamma \, J_tL_iz+\sin\gamma \, J_t'L_iz$ of the space of all vectors $\cos\gamma \, J_t\xi+\sin\gamma \, J_t'\xi$ with $\xi \in \mathcal{L}_t$.
\item[(iv)] The element $\Gamma_{i,t}P_iz$, where $\Gamma_{i,t}$ is a unitary operator from $\mathcal{G}$ onto the orthogonal complement of the subspaces in (i)--(iii) in $\mathcal{X}_t$ that depends measurably on $t$.
\end{enumerate}
The orthogonal complement in (iv) is infinite-dimensional, since it contains $\mathcal{A}_-$. Since $\mathcal{U}$ maps $L^2(\mathcal{F}_s)$ onto itself and since all elements of $L_0^2(\mathcal{F}_t)$ are stochastic integrals, $\Phi_{i,t}$ is a unitary operator on $\mathcal{X}_t$. Therefore, the operator
\begin{equation}\label{eq:recursion}
F \mapsto \E F+\int_0^1 \Phi_{i,t}\phi(t) \cdot d\mathbf{B}(t),
\end{equation}
where $\phi(t)$ are the coefficients of $F$, is again unitary and commutes with the conditional expectations given $\mathcal{F}_t$.

We define $\mathcal{U}_i$ as a fixed point of this construction. Let $\mathcal{U}_i^0 = \id$, and for $n \geq 0$ let $\mathcal{U}_i^{n+1}$ be the operator in \eqref{eq:recursion} for $\mathcal{U} = \mathcal{U}_i^n$. The coefficients of a function $F$ of order at most $m \geq 1$ have order at most $m-1$, and the operators $T_{ij}$ as well as the orthogonal projections onto the subspaces in (i) and (ii) do not increase the order. By induction over $m$ it follows that for $n \geq m$ neither $\mathcal{U}_i^nF$ nor $(\mathcal{U}_i^n)^{-1}F$ depends on $n$. As functions of finite order are dense in $L^2(\Omega,\Prob)$, the operators $\mathcal{U}_i^n$ and their inverses converge strongly as $n \to \infty$. We denote the limit of $\mathcal{U}_i^n$ by $\mathcal{U}_i$. Then $\mathcal{U}_i$ is unitary and coincides with the operator in \eqref{eq:recursion} for $\mathcal{U} = \mathcal{U}_i$. From now on, $\Phi_{i,t}$ denotes the operator that belongs to $\mathcal{U} = \mathcal{U}_i$. In particular, if $0 \leq r < t$ and if $T_{ij}z$ is a tensor $h \otimes w \otimes d$ with $h \in \mathcal{A}$, $w \in L^2((r,t);\mathcal{K})$ and $d \in L^2(\mathcal{F}_r)$, then the corresponding term in (i) or (ii) is given by the rule
\begin{equation}\label{eq:tensor}
h \otimes w \otimes d \mapsto \begin{cases} h \otimes \bigl( \int_r^t w \cdot d\mathbf{B} \bigr) \, \mathcal{U}_id, & i = j, \\ (h \otimes w) \otimes \mathcal{U}_id, & i \neq j, \end{cases}
\end{equation}
where for $i \neq j$ the tensor $h \otimes w$ is regarded as an element of $\mathcal{D}_j$.

For later use, we determine the components of $\Phi_{i,t}z$ in $\mathcal{A} \otimes L^2(\mathcal{F}_t)$ and in $\mathcal{B} \otimes L^2(\mathcal{F}_t)$. The orthogonal complement of the space in (iii) in $\mathcal{A}_+ \oplus \mathcal{B}_+$ consists of the vectors $-\sin\gamma \, J_t\xi+\cos\gamma \, J_t'\xi$ with $\xi \in \mathcal{L}_t$. Hence, the component of $\Phi_{i,t}z$ in $\mathcal{A} \otimes L^2(\mathcal{F}_t)$ is the sum of (i), which has mean zero and norm $\|T_{ii}z\|$, and of deterministic coefficients $Q_iz \in \mathcal{A}_+$ and $N_iz \in \mathcal{A}_-$ of the form
\begin{equation}\label{eq:Q}
Q_iz = J_t \bigl( \cos\gamma \, L_iz-\sin\gamma \, Y_iz \bigr), \quad \|Y_iz\|,\|N_iz\| \leq \|P_iz\|,
\end{equation}
where $Y_i$ and $N_i$ are linear and depend only on $P_iz$. Moreover, the component of $\Phi_{i,t}z$ in $\mathcal{B} \otimes L^2(\mathcal{F}_t)$ differs from $\sin\gamma \, J_t'L_iz$ by at most $\|P_iz\|$.

\section{Proof of \texorpdfstring{Proposition \ref{prop:angular}}{Proposition 4}}\label{app:angular}

We use the notation of Appendix \ref{app:construction}. For $F \in L^2(\Omega,\Prob)$ and $t \in [0,1]$, we write
$$
F_{<t} = \E(F|\mathcal{F}_t), \quad F_{>t} = F-F_{<t}.
$$
Further, we denote the coefficients of $F$ by $F(t)$ with $t \in (0,1)$, so that $F = \E F+\int_0^1 F(t) \cdot d\mathbf{B}(t)$. Conversely, let $J \subset (0,1)$ be an interval. We identify a square-integrable function $x$ on $J$ with $x(t) \in \mathcal{X}_t$ for almost every $t \in J$ with the element $\int_J x(t) \cdot d\mathbf{B}(t)$ of $L^2(\Omega,\Prob)$, and we call these elements functions on $J$. If $A$ is an operator that is defined on $\mathcal{X}_t$ for every $t \in (0,1)$, such as $L_i$ or $P_i$, then $AF$ denotes the function $t \mapsto AF(t)$ on $(0,1)$. Finally, for a function $h$ on $J$ with $h(t) \in \mathcal{K}$ we write
$$
\braket{h}{\Phi_ix} = \int_J \braket{h(t)}{\Phi_{i,t}x(t)} \, dt \in L^2(\Omega,\Prob).
$$
We denote by $\|\cdot\|_{4/3}$ the norm of $L^{4/3}(\Omega,\Prob)$, by $\|\cdot\|_1$ the trace norm, and by $C$ a positive constant that may change from line to line. For $\lambda > 0$ and a real-valued function $\xi$ we write $[\xi]_\lambda = \max\{-\lambda,\min\{\xi,\lambda\}\}$.

\begin{proof}[Proof of Proposition \ref{prop:angular}]
\textbf{Step 1. Two estimates.} We first show that all $z \in L^2(\Omega,\Prob)$ and $i \neq k$ satisfy
\begin{equation}\label{eq:two-settings}
\|z\| \leq C \bigl( \|\mathcal{U}_iz\|_{4/3}+\|\mathcal{U}_kz\|_{4/3} \bigr).
\end{equation}
The Burkholder-Davis-Gundy inequality and Doob's inequality \cite[Section IV.4]{RevuzYor1999} for the martingale $\E(\mathcal{U}_iz|\mathcal{F}_t)$ give
\begin{equation}\label{eq:bdg}
\Bigl\| \Bigl( \int_0^1 \|\Phi_{i,t}z(t)\|_{\mathcal{K} \otimes \C}^2 \, dt \Bigr)^{1/2} \Bigr\|_{4/3} \leq C\|\mathcal{U}_iz\|_{4/3}.
\end{equation}
Since the norm of an expectation is at most the expectation of the norm, the deterministic part of the coefficients of $\mathcal{U}_iz$ has norm at most $C\|\mathcal{U}_iz\|_{4/3}$. By (iii) and (iv), this implies that $\|L_iz\| \leq C\|\mathcal{U}_iz\|_{4/3}$. Moreover, we have $\E z = \E\,\mathcal{U}_iz$. Hence, \eqref{eq:two-settings} follows from \eqref{eq:pair}.

Next, we show that all $d_1,d_2,d_3 \in L^2(\Omega,\Prob)$ with $d_1+d_2+d_3 = 0$ satisfy
\begin{equation}\label{eq:three-states}
\sum_{i=1}^3 \|d_i\| \leq C\eta, \quad \eta = \sum_{i=1}^3 \|\mathcal{U}_id_i\|_{4/3}.
\end{equation}
We have just shown that $\|L_id_i\|$ and $|\E d_i|$ are at most $C\eta$. Thus, $\|S_{ij}d_i\|$ for all $i,j$ and $\|P_jd_i\|$ for $j \neq i$ are at most $C\eta$, and since $d_1+d_2+d_3 = 0$, the same holds for $\|P_id_i\|$. Now let $(j,k,\ell)$ be a cyclic permutation of $(1,2,3)$, and let $w_i = T_{ij}d_i$ for $i \in \{1,2,3\}$. By \eqref{eq:rows}, the components $(u_j,v_j)$ of $d_j$, $d_k$ and $d_\ell$ are, up to errors of norm at most $C\eta$, equal to
$$
(w_j,0), \quad \bigl( \tfrac12w_k,\tfrac{\sqrt3}2w_k \bigr), \quad \bigl( \tfrac12w_\ell,-\tfrac{\sqrt3}2w_\ell \bigr).
$$
Since their sum is zero, $\|w_k-w_\ell\|$ and $\|w_j+w_k\|$ are at most $C\eta$. Therefore, it remains to estimate $w_k$. Let $i \in \{k,\ell\}$. By (ii), the component of $\Phi_{i,t}d_i(t)$ in $\mathcal{D}_j \otimes L^2(\mathcal{F}_t)$ is equal to $\mathcal{U}_iw_k(t)$, up to an error of norm at most $C\eta$. We expand the values $w_k(t)(s) \in \mathcal{A} \otimes \mathcal{K} \otimes L^2(\mathcal{F}_s)$ with respect to orthonormal bases of $\mathcal{A}$ and $\mathcal{K}$ and denote by $w_\alpha \in L^2(\Omega,\Prob)$ the resulting components, where $\alpha$ consists of the times $s < t$ and the indices of the two basis vectors. Then \eqref{eq:two-settings}, Minkowski's integral inequality and \eqref{eq:bdg} give
$$
\begin{aligned}
\|w_k\| &= \Bigl( \int \|w_\alpha\|^2 \, d\alpha \Bigr)^{1/2} \\
&\leq C\sum_{i \in \{k,\ell\}} \Bigl( \int \|\mathcal{U}_iw_\alpha\|_{4/3}^2 \, d\alpha \Bigr)^{1/2} \\
&\leq C\sum_{i \in \{k,\ell\}} \Bigl\| \Bigl( \int |\mathcal{U}_iw_\alpha|^2 \, d\alpha \Bigr)^{1/2} \Bigr\|_{4/3} \leq C\eta,
\end{aligned}
$$
which proves \eqref{eq:three-states}.

\smallskip

\textbf{Step 2. Testing with one integral.} Suppose by contradiction that the claim in Proposition \ref{prop:angular} does not hold for $\mathcal{U}_1,\mathcal{U}_2,\mathcal{U}_3$. Then there exist orthonormal $\psi,\varphi \in L^2(\Omega,\Prob)$ and $\varepsilon > 0$, depending on an index $\nu \in \N$ that we omit, such that $\E\bigl||\mathcal{U}_i\psi|^2-|\mathcal{U}_i\varphi|^2\bigr| \leq \varepsilon$ for every $i$ and $\varepsilon \to 0$ as $\nu \to \infty$. In the following, all limits refer to $\nu \to \infty$, we denote by $o(1)$ quantities that tend to zero, and we pass to subsequences whenever necessary. Since $\|\psi_{>t}\|^2+\|\varphi_{>t}\|^2$ is continuous in $t$, tends to zero as $t \to 1$, and is at least $1$ for $t = 0$ by orthonormality, there exists $b \in (0,1)$ with $\|\psi_{>b}\|^2+\|\varphi_{>b}\|^2 = \varepsilon$. Let $I = (b,1)$, let $\mathcal{E}$ be the orthogonal complement of $L^2(\mathcal{F}_b)$, which consists of functions on $I$, and define
$$
X = \varepsilon^{-1/2} \bigl( \ket{\psi_{>b}}\bra{\psi_{<b}}-\ket{\varphi_{>b}}\bra{\varphi_{<b}} \bigr) : L^2(\mathcal{F}_b) \to \mathcal{E}.
$$
This operator has rank at most two. Since $\psi_{<b}$ and $\varphi_{<b}$ are orthonormal up to errors of order $\varepsilon$, its trace norm is bounded from above and from below by positive constants.

For $h \in L^2(I;\mathcal{K})$, a bounded $\mathcal{F}_b$-measurable function $\kappa : \Omega \to \R$ and an operator $Y = \sum_a \ket{x_a}\bra{y_a}$ of finite rank from $L^2(\mathcal{F}_b)$ to $\mathcal{E}$ we define
$$
\tau_i(\kappa,h;Y) = \sum_a \E \bigl[ \kappa \braket{h}{\Phi_ix_a} \overline{\mathcal{U}_iy_a} \bigr].
$$
This number is linear in $Y$, and its modulus is at most $\|\kappa\|_\infty\|h\|\|Y\|_1$. Recall that $\mathcal{K}$ is a real Hilbert space. We show that for $\|h\| \leq 1$ we have
\begin{equation}\label{eq:test}
|\re\tau_i(\kappa,h;X)| \leq o(1) \, \|\kappa\|_\infty,
\end{equation}
where $o(1)$ does not depend on $\kappa$ and $h$. We may assume that $\|h\| = 1$. Then $\xi = \int_I h \cdot d\mathbf{B}$ has a standard normal distribution and is independent of $\mathcal{F}_b$. Write $\mathcal{U}_i\psi = p+p'$ with $p = \mathcal{U}_i\psi_{<b}$ and $\mathcal{U}_i\varphi = q+q'$ with $q = \mathcal{U}_i\varphi_{<b}$. By the It\^o isometry, we have
$$
\sqrt\varepsilon \, \re\tau_i(\kappa,h;X) = \E \bigl[ \kappa\xi \re(\overline{p}p'-\overline{q}q') \bigr].
$$
Let $\lambda > 0$. Since $\|p'\|^2+\|q'\|^2 = \varepsilon$, replacing $\xi$ by $[\xi]_\lambda$ changes the right-hand side by at most $C\sqrt\varepsilon \, \|\kappa\|_\infty\|\xi-[\xi]_\lambda\|$. Moreover, $[\xi]_\lambda$ has mean zero and is independent of $\mathcal{F}_b$, and hence
$$
\begin{aligned}
&2\E \bigl[ \kappa[\xi]_\lambda \re(\overline{p}p'-\overline{q}q') \bigr] \\
&\quad = \E \bigl[ \kappa[\xi]_\lambda \bigl( |\mathcal{U}_i\psi|^2-|\mathcal{U}_i\varphi|^2-|p'|^2+|q'|^2 \bigr) \bigr].
\end{aligned}
$$
The modulus of this number is at most $2\lambda\varepsilon\|\kappa\|_\infty$. Dividing by $\sqrt\varepsilon$ and letting $\nu \to \infty$ and then $\lambda \to \infty$ gives \eqref{eq:test}.

\smallskip

\textbf{Step 3. The constant part.} For an interval $J \subset (0,1)$, we denote by $\ind_J$ the orthogonal projection of $L^2(\Omega,\Prob)$ onto the space of all functions on $J$. We show that $\|X\ind_{(0,b)}\|_1 \geq \beta$ for some $\beta \in (0,1)$ that does not depend on $\nu$. Suppose by contradiction that $\|X\ind_{(0,b)}\|_1 \to 0$. Let $d = X1 \in \mathcal{E}$, where $1$ is the constant function. Then $X-\ket{d}\bra{1}$ tends to zero, and $\|d\|$ is bounded from below. Thus, \eqref{eq:test} with $\kappa = 1$ and $h \in L^2(I;\mathcal{A})$ shows that the real part of $Q_id+N_id$ tends to zero in norm. Since complex conjugation interchanges $\mathcal{A}_+$ and $\mathcal{A}_-$, it follows that $\|Q_id\|-\|N_id\| \to 0$, and \eqref{eq:Q} gives $\|L_id\|^2 \leq \frac32\|P_id\|^2+o(1)$. Now take the sum over $i$. Since every $P_jd$ is a component of two of the vectors $L_1d,L_2d,L_3d$, the left-hand side is at least $2\sum_i \|P_id\|^2$. Therefore, $P_id$ and $L_id$ tend to zero for every $i$, which contradicts \eqref{eq:pair}.

\smallskip

\textbf{Step 4. Testing with two integrals.} Let $N \in \N$ and $\Lambda_N = \sum_{n=1}^N \frac1n$. Since $\|X\ind_{(t,b)}\|_1$ is continuous in $t$, there exist $0 < a_1 < \dots < a_{N+1} < b$ such that $\|X\ind_{(a_n,b)}\|_1 = \beta2^{-n}$. For $n \in \{1,\dots,N\}$ let $I_n = (a_n,a_{n+1})$ and $\rho_n = 2^nX\ind_{I_n}$. Then we have $\beta/2 \leq \|\rho_n\|_1 \leq \beta$. For an operator $\rho = \sum_a \ket{x_a}\bra{y_a}$ of finite rank from functions on $I_n$ to functions on $I$ and for $h \in L^2(I;\mathcal{A})$ and $w \in L^2(I_n;\mathcal{A})$ we define
$$
\Theta_i(\rho;h,w) = \re \sum_a \E \bigl[ \braket{h}{\Phi_ix_a} \overline{\braket{w}{\Phi_iy_a}} \bigr].
$$
We show that for every $i$ and all $h \in L^2(I;\mathcal{A})$ and $w_n \in L^2(I_n;\mathcal{A})$ of norm at most one we have
\begin{equation}\label{eq:moments}
\sum_{n=1}^N \frac1n |\Theta_i(\rho_n;h,w_n)| \leq C\sqrt{\Lambda_N}+o(1),
\end{equation}
where $C$ does not depend on $N$, and $o(1)$ does not depend on $h$ and $w_n$. This bound is useful, since $\Lambda_N \to \infty$ as $N \to \infty$.

Replacing $w_n$ by $-w_n$ if necessary, we may omit the absolute values in \eqref{eq:moments}. Let $\{i,j,k\} = \{1,2,3\}$ and $\alpha_n = 2^n/n$. Further, let $\xi_n = \int_{I_n} w_n \cdot d\mathbf{B}$ and $\hat\xi_n = [\xi_n]_{4\sqrt n}$. We apply \eqref{eq:test} to $\tau_i$ with $\kappa = \hat\xi_n$ and the function $h$, and to $\tau_j$ and $\tau_k$ with $\kappa = 1$ and the function $t \mapsto h(t) \otimes w_n$ with values in $\mathcal{D}_i$, which we denote by $h \otimes w_n$. This yields
\begin{equation}\label{eq:combination}
\begin{split}
\sum_{n=1}^N \alpha_n \re \bigl( &\tau_i(\hat\xi_n,h;X)-\tau_j(1,h \otimes w_n;X) \\
&-\tau_k(1,h \otimes w_n;X) \bigr) = o(1).
\end{split}
\end{equation}
Let $\zeta_1,\zeta_2 \in \mathcal{E}$ be orthonormal vectors whose span contains the range of $X$. Then $X$ is the sum of the operators $\ket{\zeta}\bra{y}$ with $\zeta \in \{\zeta_1,\zeta_2\}$ and $y = X^\dagger\zeta$, and we consider one of them. Notice that $\|y_{>a_n}\| \leq \|X\ind_{(a_n,b)}\|_1 \leq 2^{-n}$.

Let $p_n = \mathcal{U}_iy_{<a_n}$. Since $\Phi_{i,t}$ and $\Phi_{j,t}$ are isometries that act on the tensors $h(t) \otimes w_n \otimes y_{<a_n} \in \mathcal{Y}_t$ as in \eqref{eq:tensor}, we have
$$
\begin{aligned}
\E \bigl[ \xi_n \braket{h}{\Phi_i\zeta} \overline{p_n} \bigr] &= \braket{h \otimes w_n \otimes y_{<a_n}}{T_{ii}\zeta}, \\
\E \bigl[ \braket{h \otimes w_n}{\Phi_j\zeta} \overline{\mathcal{U}_jy_{<a_n}} \bigr] &= \braket{h \otimes w_n \otimes y_{<a_n}}{T_{ji}\zeta},
\end{aligned}
$$
and the second identity also holds for $k$ in place of $j$. Since $T_{ii} = T_{ji}+T_{ki}$ by \eqref{eq:rows}, these terms cancel in \eqref{eq:combination}. For $\tau_j$, it remains to consider $y_{>a_n}$ in place of $y_{<a_n}$. Since the functions $w_n$ have disjoint supports, the sum of these terms over $n$ is at most
$$
\Bigl\| \sum_{n=1}^N \alpha_n(h \otimes w_n) \otimes \mathcal{U}_jy_{>a_n} \Bigr\| \leq \Bigl( \sum_{n=1}^N \alpha_n^24^{-n} \Bigr)^{1/2} \leq C,
$$
and the same holds for $\tau_k$. For $\tau_i$, we show that $p = \mathcal{U}_iy$ and $c_n = \braket{w_n}{\Phi_iy}$ satisfy
\begin{equation}\label{eq:remainder}
\Bigl\| \sum_{n=1}^N \alpha_n \bigl( \hat\xi_np-\xi_np_n-c_n \bigr) \Bigr\| \leq C\sqrt{\Lambda_N}.
\end{equation}
As $\alpha_n = 2^n/n$, the terms with $c_n$ in \eqref{eq:combination} add up to the left-hand side of \eqref{eq:moments}, so that \eqref{eq:moments} follows from the Cauchy-Schwarz inequality.

To prove \eqref{eq:remainder}, let $\delta_l = p_{l+1}-p_l$ for $l \leq N$ and $\delta_{N+1} = p-p_{N+1}$. Writing $p = p_n+\sum_{l \geq n} \delta_l$ and interchanging the two sums, we see that the sum in \eqref{eq:remainder} is equal to
$$
\sum_{l=1}^{N+1} \Bigl( \delta_l\sum_{n \leq l} \alpha_n\hat\xi_n+\alpha_l(\hat\xi_l-\xi_l)p_l-\alpha_lc_l \Bigr),
$$
where $\alpha_{N+1} = 0$. The sum over $n \leq l$ is bounded by $C2^l/\sqrt l$, the function $\hat\xi_l-\xi_l$ is independent of $\mathcal{F}_{a_l}$ and has norm at most $Ce^{-2l}$, and $\|\delta_l\|$ and $\|c_l\|$ are at most $2^{-l}$. Hence, the norm of the $l$-th summand is at most $C/\sqrt l$. Moreover, $\xi_l\delta_l$ and $c_l$ have the same conditional expectation given $\mathcal{F}_{a_l}$ by the It\^o isometry. Thus, the conditional expectation of the $l$-th summand is equal to that of $\alpha_l(\hat\xi_l-\xi_l)\delta_l$, and its norm is at most $Ce^{-l}$. After subtracting these conditional expectations, the summands are martingale differences and therefore pairwise orthogonal. This proves \eqref{eq:remainder}.

\smallskip

\textbf{Step 5. The key inequality.} We show that there exist numbers $e_1,\dots,e_N \geq 0$ such that
\begin{equation}\label{eq:key}
\begin{split}
&\sum_{i=1}^3 \bigl( \|L_i\rho_nL_i^\dagger\|_1+\|P_i\rho_n\|_1 \bigr) \leq Ce_n, \quad n \in \{1,\dots,N\}, \\
&\sum_{n=1}^N \frac{e_n}n \leq C\sqrt{\Lambda_N}+o(1),
\end{split}
\end{equation}
where $C$ does not depend on $N$. To do so, fix $n$ and let $\rho = \rho_n$. By polar decomposition, there exists a partial isometry $K : L^2(I_n;\mathcal{A}_+) \to L^2(I;\mathcal{A}_+)$ whose range is contained in the range of $Q_iX$ such that $\operatorname{tr}(K^\dagger Q_i\rho Q_i^\dagger) = \|Q_i\rho Q_i^\dagger\|_1$. Let $O = K+\overline{K}$, where $\overline{K} : L^2(I_n;\mathcal{A}_-) \to L^2(I;\mathcal{A}_-)$ arises from $K$ by complex conjugation. Then $O$ is a contraction that maps real functions to real functions, and there are orthonormal functions $h_1,\dots,h_4 \in L^2(I;\mathcal{A})$ that depend only on $i$ and $X$ and whose complex span contains the range of $O$. Let $R_i$ be the operator that maps $z$ to (i). Since (i) has mean zero, the sum $\sum_l \Theta_i(\rho;h_l,O^\dagger h_l)$ is equal to
$$
\re \bigl( \operatorname{tr}(K^\dagger Q_i\rho Q_i^\dagger)+\operatorname{tr}(\overline{K}{}^\dagger N_i\rho N_i^\dagger)+\operatorname{tr}((O \otimes \id)^\dagger R_i\rho R_i^\dagger) \bigr).
$$
As $\|R_i\rho R_i^\dagger\|_1 = \|T_{ii}\rho T_{ii}^\dagger\|_1$, it follows that
\begin{equation}\label{eq:trace}
\sum_{i=1}^3 \|Q_i\rho Q_i^\dagger\|_1 \leq \sum_{i=1}^3 \bigl( \|N_i\rho N_i^\dagger\|_1+\|T_{ii}\rho T_{ii}^\dagger\|_1 \bigr)+e_n,
\end{equation}
where $e_n$ is the sum of the numbers $|\Theta_i(\rho;h_l,O^\dagger h_l)|$ over $i$ and $l$. Since $h_l$ does not depend on $n$, the second estimate in \eqref{eq:key} follows from \eqref{eq:moments}.

Next, we compare the terms in \eqref{eq:trace}. For every cyclic permutation $(j,k,\ell)$ of $(1,2,3)$, it follows from \eqref{eq:rows} that
$$
\tfrac32 \, T_{jj}\rho T_{jj}^\dagger = S_{kj}\rho S_{kj}^\dagger+S_{\ell j}\rho S_{\ell j}^\dagger-\tfrac12 \, S_{jj}\rho S_{jj}^\dagger.
$$
Moreover, every $P_j$ is a component of two of the operators $L_1,L_2,L_3$. Since the trace norm of an operator is at least the sum of the trace norms of its diagonal blocks, we obtain
\begin{equation}\label{eq:frustration}
\begin{split}
&\sum_{i=1}^3 \bigl( \tfrac32\|T_{ii}\rho T_{ii}^\dagger\|_1+2\|P_i\rho P_i^\dagger\|_1 \bigr) \\
&\quad \leq \sum_{i=1}^3 \|L_i\rho L_i^\dagger\|_1.
\end{split}
\end{equation}
We denote the right-hand side of \eqref{eq:frustration} by $\Sigma$. Further, let $\{i,j,k\} = \{1,2,3\}$. By \eqref{eq:pair}, the operator $z \mapsto (L_jz,L_kz)$ has a left inverse of norm at most $\sqrt2$. Since $P_i$ is a component of both $L_j$ and $L_k$, it follows that
\begin{equation}\label{eq:absorb}
\|P_i\rho\|_1 \leq \sqrt2 \, \bigl( \|L_j\rho L_j^\dagger\|_1+\|L_k\rho L_k^\dagger\|_1 \bigr),
\end{equation}
and $\|\rho P_i^\dagger\|_1$ satisfies the same bound. Thus, the sum of these six trace norms is at most $4\sqrt2 \, \Sigma$. As $Y_iz$ and $N_iz$ arise from $P_iz$ by contractions, \eqref{eq:Q} shows that the left-hand side of \eqref{eq:trace} is at least $(\cos^2\gamma-6\sin\gamma) \, \Sigma$, and \eqref{eq:frustration} shows that the first sum on the right-hand side is at most $\frac23\Sigma$. Since $\cos^2\gamma-6\sin\gamma-\frac23 > \frac14$, this gives $\Sigma \leq 4e_n$, and the first estimate in \eqref{eq:key} follows from \eqref{eq:absorb}.

\smallskip

\textbf{Step 6. Conclusion.} Since $N$ is arbitrary and $\Lambda_N \to \infty$, \eqref{eq:key} shows that we can choose $N$ and $n$ depending on $\nu$ such that $\rho = \rho_n$ satisfies $\|L_i\rho L_i^\dagger\|_1 \to 0$ and $\|P_i\rho\|_1 \to 0$ for every $i$. The rank of $\rho$ is at most two, and the second largest singular value of $\rho$ is bounded from below. Indeed, as $\|\rho\|_1 \geq \beta/2$, there would otherwise exist unit vectors $x$ and $y$ with $\|L_ix\|\|L_iy\| \to 0$ for every $i$, whereas by \eqref{eq:pair} each of the two factors is at least $\frac12$ for at least two indices $i$. Since the rank of $X$ is at most two, it follows that $X$ and $\rho$ have the same range, and that $\|P_iX\|_1 \to 0$ for every $i$.

Now let $\zeta$ be a function on $I$ with $\zeta(t) \in \mathcal{L}_t$ and $\|\zeta\| \leq 1$. We apply \eqref{eq:test} to the functions $h = \sqrt2\re J_t'\zeta$ and $h = \sqrt2\im J_t'\zeta$, which have values in $\mathcal{B}$. Since $\mathcal{B}_+$ and $\mathcal{B}_-$ are orthogonal, we have $\|h\| = \|\zeta\|$, and for every function $z$ with $z(t) \in \mathcal{L}_t$ the number $\braket{h}{J_t'z}$ is equal to $\braket{\zeta}{z}/\sqrt2$ and $i\braket{\zeta}{z}/\sqrt2$, respectively. Since $\|P_iX\|_1 \to 0$, the component of $\Phi_{i,t}$ in $\mathcal{B} \otimes L^2(\mathcal{F}_t)$ can be replaced by $\sin\gamma \, J_t'L_i$ (see Step 3 of Appendix \ref{app:construction}). Therefore, the function $D = \mathcal{U}_iX^\dagger L_i^\dagger\zeta$ satisfies $\E[\kappa\re D] \to 0$ and $\E[\kappa\im D] \to 0$ uniformly for all $\mathcal{F}_b$-measurable $\kappa : \Omega \to [-1,1]$ and all $\zeta$. Choosing $\kappa$ as the sign of $\re D$ and of $\im D$ gives $\E|D| \to 0$, and H\"older's inequality yields
\begin{equation}\label{eq:null}
\|\mathcal{U}_iX^\dagger L_i^\dagger\zeta\|_{4/3} \to 0 \quad \text{uniformly for } \|\zeta\| \leq 1.
\end{equation}

Finally, let $(j,k,\ell)$ be a cyclic permutation of $(1,2,3)$, and let $u$ be a function on $I$ with $u(t) \in \mathcal{Y}_t$ and $\|u\| \leq 1$. Define $d_j = -X^\dagger S_{jj}^\dagger u$, $d_k = X^\dagger S_{kj}^\dagger u$ and $d_\ell = X^\dagger S_{\ell j}^\dagger u$. Since $S_{jj} = S_{kj}+S_{\ell j}$ by \eqref{eq:rows}, we have $d_1+d_2+d_3 = 0$. Moreover, $S_{ij}$ is a component of $L_i$. Hence, \eqref{eq:null} and \eqref{eq:three-states} show that $d_1,d_2,d_3$ tend to zero uniformly in $u$, and it follows that $\|S_{ij}X\| \to 0$ for all $i,j$. Together with $\|P_iX\|_1 \to 0$ this gives $\|L_iX\| \to 0$ for every $i$, and \eqref{eq:pair} yields $\|X\| \to 0$. Since the rank of $X$ is at most two, this contradicts the lower bound for $\|X\|_1$, which completes the proof.
\end{proof}

\section{Proof of \texorpdfstring{Proposition \ref{prop:two}}{Proposition 5}}\label{app:twosettings}

\begin{proof}
We first show that it suffices to prove the following claim: for every unitary operator $V$ on $L^2(X,\mu)$ and every $\delta > 0$ there exist orthogonal unit vectors $x,y \in L^2(X,\mu)$ such that $|x| = |y|$ and $\| \, |Vx|-|Vy| \, \| < \delta$. Indeed, if $x$ and $y$ are such vectors for $V = U_2U_1^\dagger$, then $\psi = U_1^\dagger x$ and $\varphi = U_1^\dagger y$ have the asserted properties.

To prove the claim, let $N \geq 2$ be an integer with $N > 6/\delta^2$. We start by showing that there exist pairwise disjoint measurable sets $E_1,\dots,E_{N^2}$ of finite positive measure. Suppose by contradiction that this is not the case, and let $E_1,\dots,E_M$ be a family of pairwise disjoint measurable sets of finite positive measure with the largest possible number $M$ of elements. Then no set $E_i$ is the union of two disjoint measurable sets of positive measure, and hence every $f \in L^2(X,\mu)$ is constant almost everywhere on $E_i$. Moreover, the complement $Z$ of $E_1 \cup \dots \cup E_M$ contains no measurable set of finite positive measure. Since the sets $\{|f| > \tau\} \cap Z$ with $\tau > 0$ have finite measure, every $f \in L^2(X,\mu)$ vanishes almost everywhere on $Z$. Consequently, $L^2(X,\mu)$ is spanned by $\ind_{E_1},\dots,\ind_{E_M}$, which contradicts the assumption that $L^2(X,\mu)$ is infinite-dimensional.

Next, for $k \in \{1,\dots,N\}$ we define the unit vectors $e_k = \mu(E_k)^{-1/2}\ind_{E_k}$ and $h_k = V^\dagger e_k$. Since the sets $E_i$ are pairwise disjoint, we have
$$
\sum_{i=1}^{N^2} \sum_{k=1}^N \|\ind_{E_i}h_k\|^2 \leq \sum_{k=1}^N \|h_k\|^2 = N.
$$
Hence, there exists $i \in \{1,\dots,N^2\}$ such that the set $A = E_i$ satisfies $\|\ind_Ah_k\|^2 \leq 1/N$ for every $k \in \{1,\dots,N\}$. Let $a = \mu(A)^{-1/2}\ind_A$. Since the sets $E_1,\dots,E_N$ are pairwise disjoint and $\|Va\| = 1$, there exists $k \in \{1,\dots,N\}$ such that $\|\ind_{E_k}Va\|^2 \leq 1/N$. We fix such a $k$ and define
$$
r = \|\ind_{X \setminus A}h_k\|, \quad b = r^{-1}\ind_{X \setminus A}h_k.
$$
Then we have $r^2 = 1-\|\ind_Ah_k\|^2 \geq 1-1/N > 0$, and since $h_k = \ind_Ah_k+rb$, it follows that
\begin{equation}\label{eq:b-close}
\begin{split}
\|b-h_k\|^2 &= (1-r)^2+1-r^2 = 2(1-r) \\
&\leq 2(1-r^2) \leq \frac2N.
\end{split}
\end{equation}

Now define $x = (a+b)/\sqrt2$ and $y = (a-b)/\sqrt2$. Since $a$ and $b$ are unit vectors with disjoint supports, $x$ and $y$ are orthogonal unit vectors with $|x| = |y|$. Further, all $z,w \in \C$ satisfy $||z+w|-|z-w|| \leq 2\min\{|z|,|w|\}$. Applying this inequality pointwise with $z = Va$ and $w = Vb$, and bounding the minimum by $|Va|$ on $E_k$ and by $|Vb|$ on $X \setminus E_k$, we obtain 
$$
\bigl\| \, |Vx|-|Vy| \, \bigr\|^2 \leq 2\|\ind_{E_k}Va\|^2+2\|\ind_{X \setminus E_k}Vb\|^2.
$$
Since $Vh_k = e_k$ vanishes on $X \setminus E_k$, we have $\|\ind_{X \setminus E_k}Vb\| = \|\ind_{X \setminus E_k}V(b-h_k)\| \leq \|b-h_k\|$, and together with \eqref{eq:b-close} it follows that
$$
\bigl\| \, |Vx|-|Vy| \, \bigr\|^2 \leq \frac2N+\frac4N < \delta^2,
$$
which proves the claim.
\end{proof}

\end{document}